\documentclass[10pt,aps,prc,twocolumn,superscriptaddress,nofootinbib,floatfix]{revtex4-2}
\usepackage{amsmath,amssymb,bm}
\usepackage{array}
\usepackage{graphicx}
\usepackage{booktabs}
\usepackage{xcolor}

\begin{document}

\title{Distinguishability of Neutron Star Equations of State with Next-Generation Gravitational-Wave Detectors}

\author{Dae Ik Kim}
\email{di.kim.phys@gmail.com}
\affiliation{Department of Physics, Pusan National University, Busan 46241, Korea}
\affiliation{Center for Exotic Nuclear Studies, Institute for Basic Science, Daejeon 34126, Korea}

\author{Gyeongbin Park}
\email{gbpark276@pusan.ac.kr}
\thanks{These authors contributed equally to this work.}
\affiliation{Department of Physics, Pusan National University, Busan 46241, Korea}

\author{Hee-Suk Cho}
\email{chohs1439@gmail.com}
\thanks{These authors contributed equally to this work.}
\affiliation{Department of Physics, Pusan National University, Busan 46241, Korea}
\affiliation{Extreme Physics Institute, Pusan National University, Busan 46241, Korea}

\author{Chang-Hwan Lee}
\email[Corresponding author: ]{clee@pusan.ac.kr}
\affiliation{Department of Physics, Pusan National University, Busan 46241, Korea}

\date{\today}

\begin{abstract}
The tidal deformability of neutron stars, first constrained by the binary neutron star merger GW170817, provides a direct probe of the dense matter equation of state. In this work, we construct neutron star equations of state from three relativistic mean field parameter sets, Liu, NL3, and QMC, and examine how well they can be distinguished through the binary tidal deformability $\tilde{\Lambda}$ with the second-generation LIGO A$+$ and the third-generation Einstein Telescope. The posterior probability density functions of $\tilde{\Lambda}$ are obtained for a GW170817-like signal using Fisher matrix analysis with the TaylorF2 waveform. For LIGO A$+$, only the NL3 posterior is clearly separated, while those of Liu and QMC are only marginally resolved; with the Einstein Telescope the posteriors become much narrower and all three equations of state are mutually distinguishable. Taking the Liu--QMC pair as the limiting case, the two models can be distinguished at the $1\sigma$ level out to approximately 100~Mpc with LIGO A$+$, whereas the Einstein Telescope extends this range to approximately 700~Mpc.
\end{abstract}


\maketitle

\section{Introduction}  

The detection of gravitational waves from the binary neutron star merger GW170817 opened a new era of multi-messenger astronomy and astrophysics~\cite{Abbott2017,Abbott2017ApJ,Abbott2018}. In particular, the tidal deformability inferred from GW170817 provided a new observational probe of the properties of dense nuclear matter~\cite{Kim2018,Choi2019,Kim2020,Choi2020,Kim2021,Park2025}.

Complementary constraints on the neutron star equation of state have been obtained from X-ray observations by NICER of PSR J0030+0451~\cite{Miller:2019cac,Riley:2019yda} and PSR J0740+6620~\cite{Miller:2021qha,Riley:2021pdl}, which have provided important information on the mass--radius relation of neutron stars. In addition, the detection of GW190814~\cite{Abbott2020}, which includes a $2.6\,M_\odot$ compact object of uncertain classification, highlighted the importance of determining the maximum mass that can be supported by a neutron star.
 
To connect these astrophysical observations with the properties of dense nuclear matter, a reliable description of the neutron star equation of state is essential. In this article, we calculate neutron star properties using relativistic mean field theory with parameterizations employed in our recent DJBUU studies~\cite{Kim:2026znk,Kim:2026kkf}. Three different relativistic mean field parameterizations are used in our analysis. The binding energy of symmetric nuclear matter and the symmetry energy are compared for the selected parameterizations. From these parameterizations, we obtain the dense matter equations of state and calculate the macroscopic properties of neutron stars, such as mass, radius, and tidal deformability. Finally, we calculate the probability density functions of the binary tidal deformability for LIGO A$+$ and the Einstein Telescope and examine the distinguishability of the selected equations of state. Our results show that the distinguishability of the equations of state is substantially improved with the Einstein Telescope.

The remainder of this article is organized as follows.
In Sec.~\ref{sec:theory}, the theoretical framework used in this work is summarized.
In Sec.~\ref{sec:tidal}, a basic description of the tidal deformability of binary neutron stars is summarized.
In Sec.~\ref{sec:Fisher}, we explore the distinguishability of different equations of state by examining the probability density functions of the tidal deformability derived from Fisher matrix analysis for LIGO A$+$ and the Einstein Telescope.
In Sec.~\ref{sec:diss}, we summarize our work and discuss future possibilities.

\section{Theoretical Framework}
\label{sec:theory}

We describe dense nuclear matter in equilibrium within the relativistic mean field framework.
We consider two realizations of this framework: the quantum hadrodynamics (QHD) model~\cite{Liu:2001iz,Lalazissis:1996rd}, in which the nucleon is treated as a point particle, and the quark-meson coupling (QMC) model~\cite{Tsushima:2022PTEP}, in which the nucleon is treated as three quarks directly coupled to the meson fields inside the bag.
The Lagrangian density in relativistic mean field theory is given by
\begin{equation}
\begin{aligned}
\mathcal{L} &= \bar{\psi}\big(i\gamma_{\mu}\partial^{\mu} 
             - m^*_{N}
             - g_{\omega} \gamma_\mu \omega^\mu 
             - g_{\rho} \gamma_\mu\vec{\tau}\cdot\vec{\rho}^{\mu}
             \big)\psi\\
            &+ \frac{1}{2} \bigl(\partial_\mu \sigma \partial^\mu \sigma - m_\sigma^2 \sigma^2\bigr)
            +\frac{1}{2}m_{\omega}^2\omega_{\mu}\omega^{\mu} \\
            &- \frac{1}{4} \Omega_{\mu\nu} 
            \Omega^{\mu\nu} 
             +  \frac{1}{2} m_{\rho}^2 \vec{\rho}_{\mu}\cdot\vec{\rho}^\mu
           - \frac{1}{4} \vec{R}_{\mu\nu} \cdot \vec{R}^{\mu\nu} \\
           &-U_\text{NL}(\sigma)
\label{eq:lagrangian_den}
\end{aligned}
\end{equation}
where $\psi$ is the nucleon field and $m^*_N$ is the effective Dirac mass of the nucleon defined as
\begin{equation}
    m_N^* = m_N -g_\sigma\sigma + \frac{1}{2}a_N(g_\sigma\sigma)^2
\end{equation}
with bare nucleon mass $m_N$, and $\sigma$ is the scalar-isoscalar meson field. The coefficient $a_N$ vanishes in the QHD model and is determined at the quark
level in the QMC model.
The meson masses
$m_\sigma$, $m_\omega$, $m_\rho$ correspond to the masses of $\sigma, \omega, \rho$ fields,
and $\omega^\mu$ and $\vec\rho^\mu$ are the vector-isoscalar and vector-isovector meson fields, respectively. 
The vector field strength tensors for $\omega$ and $\rho$ mesons are given by
\begin{equation}
        \Omega_{\mu\nu} = \partial_\mu\omega_\nu - \partial_\nu\omega_\mu,  ~
        \vec{R}_{\mu\nu} = \partial_\mu \vec\rho_\nu - \partial_\nu \vec\rho_\mu,
\end{equation}
and the non-linear potential for the scalar meson field is given as
\begin{equation}
        U_\text{NL}(\sigma) 
        = \frac{1}{3} g_2 \sigma^3 + \frac{1}{4} g_3 \sigma^4  .
\end{equation}

The binding energy per nucleon for the nuclear matter can be represented as
\begin{eqnarray}
    E(\rho_B,\delta) &=& \epsilon/\rho_B- m_N  \nonumber \\    
                &=& E_0(\rho_B) +E_\mathrm{sym}(\rho_B)\delta^2 +\mathcal{O}(\delta^4)
\end{eqnarray}
where $\epsilon$ is the energy density, $\rho_B$ is the baryon density, 
$\delta= (\rho_n-\rho_p)/\rho_B$ represents the isospin asymmetry, and 
the energy per nucleon of symmetric nuclear matter $E_0(\rho_B)$ and the symmetry energy $E_{\rm sym}(\rho_B)$ correspond to 
\begin{eqnarray}
    E_0 (\rho_B) &=& E_0 +\frac{1}{2}K_0\chi^2+\mathcal{O}(\chi^3), \\
    E_\mathrm{sym} (\rho_B) &=& S_0 +L\chi+\frac{1}{2}K_\mathrm{sym}\chi^2+\mathcal{O}(\chi^3)
    \label{eq:Esym}
\end{eqnarray}
where $\rho_0$ is the saturation density and  $\chi = (\rho_B-\rho_0)/3\rho_0$.
The parameter sets used in this work~\cite{Liu:2001iz,Lalazissis:1996rd,Tsushima:2022PTEP} are summarized in Table~\ref{tab:constants}.
The nuclear matter properties for these parameters are summarized in Table~\ref{tab:properties}.

\begin{figure}[t]
\centering
\includegraphics[width=0.95\linewidth]{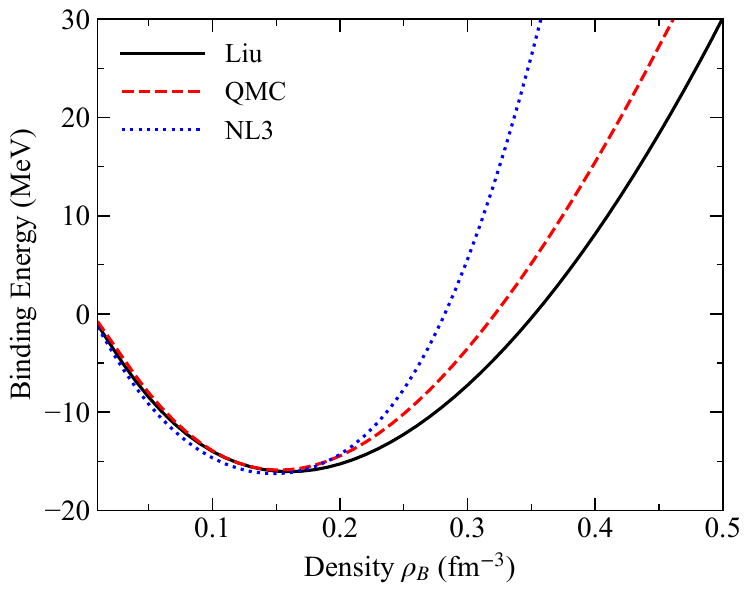}
\caption{Binding energy for symmetric nuclear matter as a function of baryon density.}
\label{fig:binding_energy}
\end{figure}

\begin{figure}[t]
\centering
\includegraphics[width=0.95\linewidth]{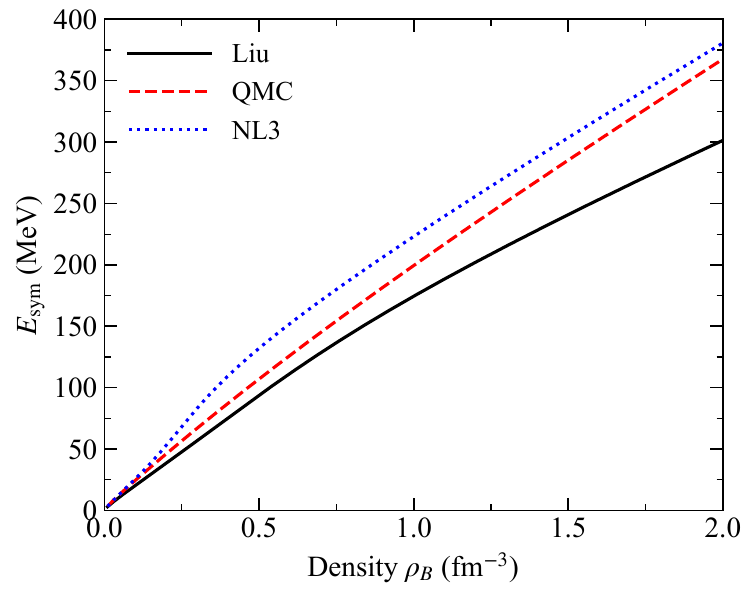}
\caption{Symmetry energy as a function of baryon density.}
\label{fig:Esym}
\end{figure}

The binding energy of symmetric matter and the symmetry energy for the selected parameter sets are plotted in Fig.~\ref{fig:binding_energy} and Fig.~\ref{fig:Esym}, respectively. In both cases the results strongly depend on the model beyond the saturation density. The stiffest binding energy curve, obtained with NL3, reflects its small Dirac effective mass, $m^*/m = 0.6$ at saturation, since a smaller effective mass leads to a stiffer equation of state. Note that the differences between the Liu and QMC curves are not significant; they mainly come from the slightly different saturation densities of the two parameter sets, $\rho_0 = 0.16$ and $0.15~\mathrm{fm}^{-3}$, respectively.

\begin{table}[b]
\centering
\caption{Selected coupling constants used in this work~\cite{Liu:2001iz,Lalazissis:1996rd,Tsushima:2022PTEP}.}
\label{tab:constants}
\renewcommand{\arraystretch}{1.2}
\setlength{\tabcolsep}{5pt} 
\begin{tabular}{lcccccc}
\hline
Model & $g_\sigma$ & $g_\omega$ & $g_\rho$ & $g_2$ & $g_3$ & $a_N$ \\
 & & & & (fm$^{-1}$) & & (fm) \\
\hline
Liu & 8.96 & 9.24 & 3.77 & 23.7 & $-30.9$ & 0 \\
NL3 & 10.22 & 12.87 & 4.46 & 10.5 & $-29.0$ & 0 \\
QMC & 8.23 & 8.15 & 4.67 & 0 & 0 & 0.18 \\
\hline
\end{tabular}
\end{table}

\begin{table}[b]
\centering
\caption{Nuclear matter properties with the selected coupling constants given in Table~\ref{tab:constants}~\cite{Liu:2001iz,Lalazissis:1996rd,Tsushima:2022PTEP}.}
\label{tab:properties}
\renewcommand{\arraystretch}{1.2}
\setlength{\tabcolsep}{2.0pt} 
\begin{tabular}{lccccccc}
\hline
Model & $\rho_0$ & $m^*/m$ & $E_0$ & $K_0$ & $S_0$ & $L$ & $K_{sym}$ \\
 & (fm$^{-3}$) & & (MeV) & (MeV) & (MeV) & (MeV) & (MeV) \\
\hline
Liu & 0.16 & 0.75 & $-15.9$ & 240 & 30.5 & 87.0 & 3.67 \\
NL3 & 0.15 & 0.6 & $-16.1$ & 272 & 37.3 & 118 & 101 \\
QMC & 0.15 & 0.8 & $-15.7$ & 282 & 36.0 & 98.6 & -16.8 \\
\hline
\end{tabular}
\end{table}

\section{Tidal Deformability}
\label{sec:tidal}

\begin{figure}[t]
\centering
\includegraphics[width=0.95\linewidth]{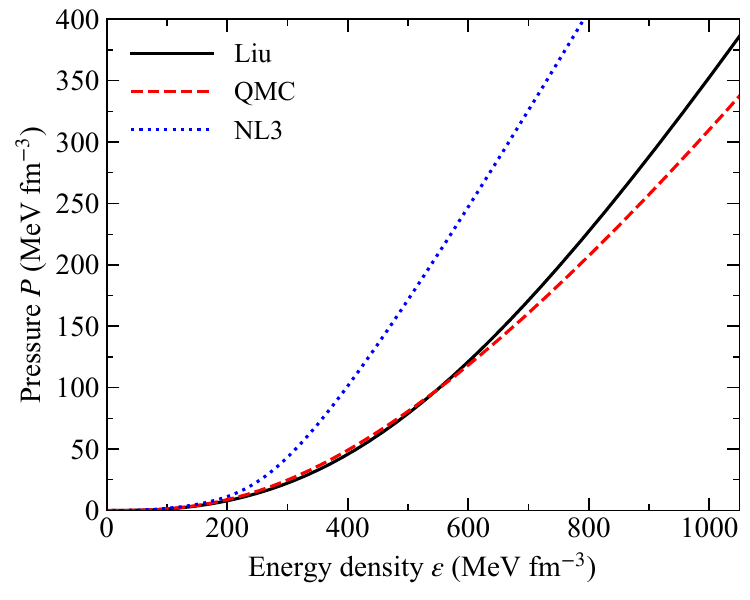}
\caption{Equations of state for neutron star matter.}
\label{fig:EoS}
\end{figure}

\begin{figure}[t]
\centering
\includegraphics[width=0.95\linewidth]{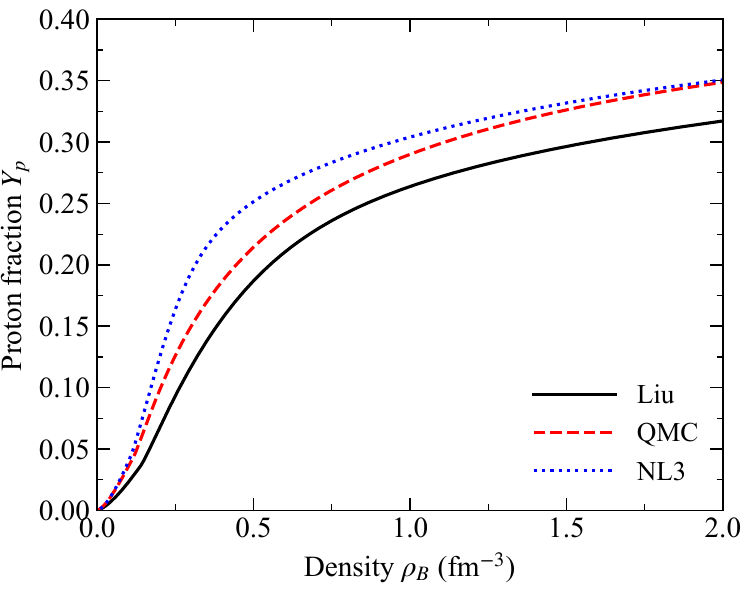}
\caption{Proton fraction of neutron star matter.}
\label{fig:Yp}
\end{figure}

Neutron stars are composed of multiple structures, such as crust, inner core, and outer core. The density of the inner core is expected to reach several times the saturation density, where exotic degrees of freedom may appear. However, in this work, we assume that the relativistic mean field model described earlier can be applied to such high densities. We use the BPS equation of state~\cite{Baym:1971pw} for the low-density region below $0.3\rho_T$, and the region between $0.3\rho_T$ and $\rho_T$ is described by a spline interpolation that smoothly connects the BPS equation of state to the core equation of state obtained from the relativistic mean field models.
The transition density is taken to depend linearly on the symmetry energy slope
parameter $L$ as~\cite{Ducoin:2011fy}
\begin{equation}
    \rho_T= (-3.75 \times 10^{-4}\times L + 0.0963) ~\mathrm{fm}^{-3}.
\end{equation}
The equations of state of $\beta$-equilibrated neutron star matter are
summarized in Fig.~\ref{fig:EoS}. Neutron star matter is assumed to
consist of neutrons, protons, electrons, and muons, subject to
$\beta$-equilibrium, $\mu_n = \mu_p + \mu_e$ and $\mu_\mu = \mu_e$,
and charge neutrality, $\rho_p = \rho_e + \rho_\mu$. The resulting
proton fraction is shown in Fig.~\ref{fig:Yp}.

\begin{figure}[t]
\centering
\includegraphics[width=0.95\linewidth]{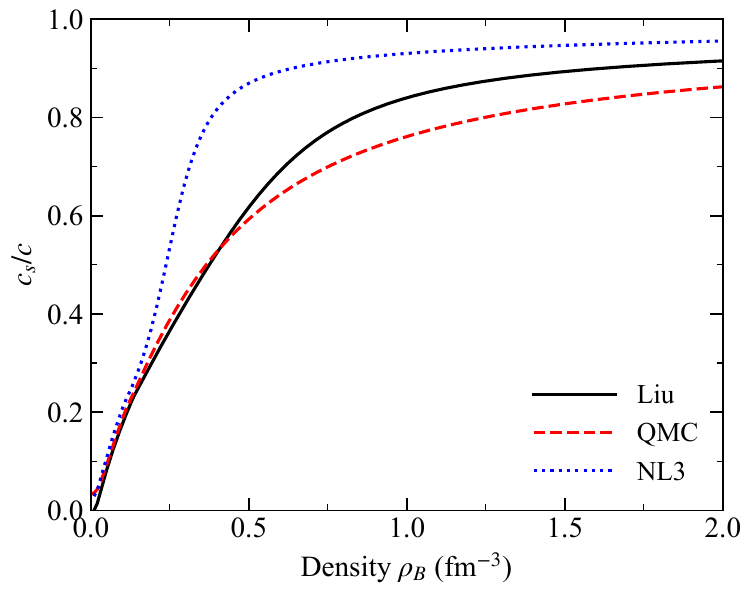}
\caption{Sound speed of neutron star matter.}
\label{fig:cs}
\end{figure}

The sound speed of neutron star matter is summarized in Fig.~\ref{fig:cs}.
Although the relativistic mean field theory is extrapolated to very high densities, causality is not violated over the density range considered.

\begin{figure}[t]
\centering
\includegraphics[width=0.95\linewidth]{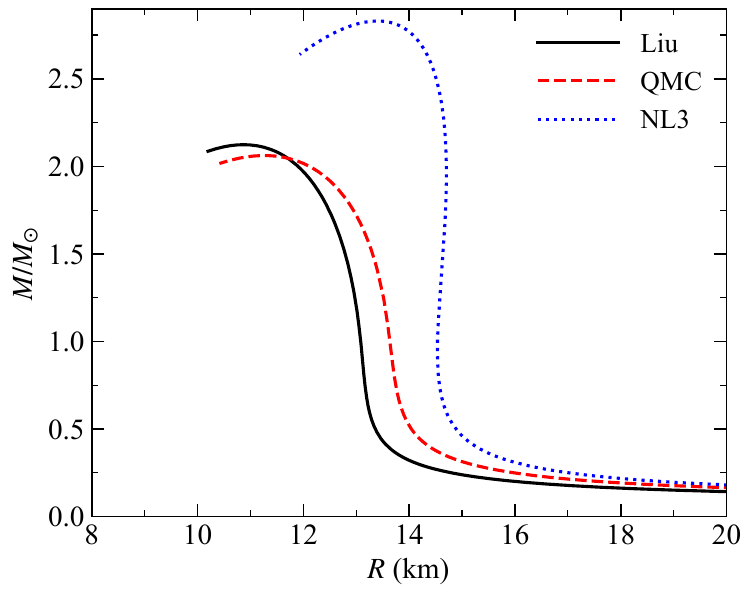}
\caption{Mass and radius of neutron stars for selected models.}
\label{fig:MR}
\end{figure}

For a given equation of state, the neutron star structure can be obtained
by solving the Tolman--Oppenheimer--Volkoff (TOV) equations,
\begin{equation}
\frac{dP(r)}{dr} = - \frac{G\left(\varepsilon(r)+P(r)\right)
\left(m(r)+4\pi r^3 P(r)\right)}{r^2\left(1-\frac{2Gm(r)}{r}\right)},
\end{equation}
\begin{equation}
\frac{dm(r)}{dr} = 4\pi r^2 \varepsilon(r).
\end{equation}
The mass-radius relation of neutron star is shown in Fig.~\ref{fig:MR}.

\begin{figure}[t]
\centering
\includegraphics[width=0.95\linewidth]{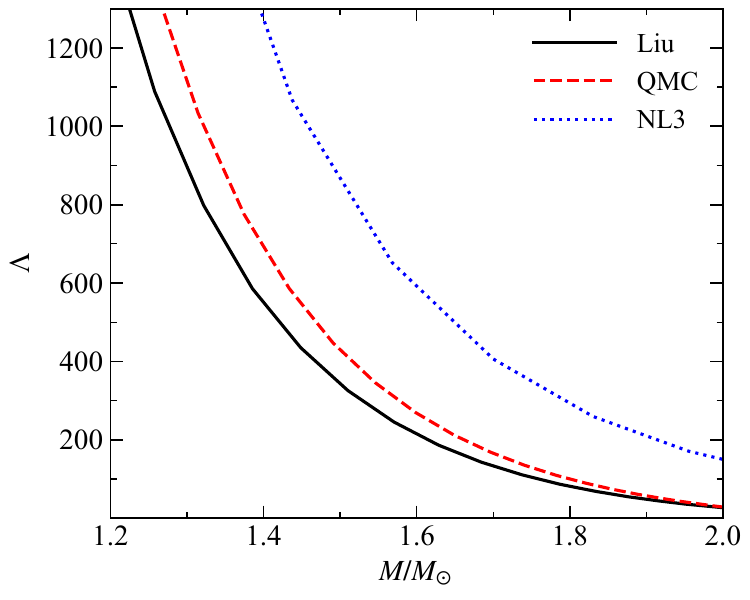}
\caption{Tidal deformability of neutron stars for given masses.}
\label{fig:tid}
\end{figure}

Tidal Love number $k_2$ and the tidal deformability $\lambda$ are related as
\begin{equation}
k_2 = \frac{3}{2} G\lambda R^{-5},
\end{equation}
where the tidal Love number $k_2$ is a dimensionless parameter that quantifies the response of a neutron star due to the tidal field generated by its companion star, and $R$ is the radius of the neutron star. Tidal Love number $k_2$ depends on the compactness parameter $C$
\begin{equation}
C\equiv GM/Rc^2, 
\end{equation}
and the inner structure of neutron star. In general, it tends to decrease for both small and large mass neutron stars. Since the radius decreases as mass increases, the change in the quadrupole moment decreases, leading to the smaller $k_2$. For a black hole, $k_2=0$. On the other hand, even though the radius increases as mass decreases, the dominant portion of the mass lies in the central part of the neutron star, leading to the small $k_2$.

The tidal deformability is measured by the phase shift of the gravitational waves which pass through laser interferometry. The dimensionless tidal deformability $\Lambda$ has been used,
\begin{equation}
\Lambda = \frac{2}{3}k_2 C^{-5}.
\end{equation}
The dimensionless tidal deformability can be estimated using the neutron star equation of state obtained by solving the TOV equation. The tidal deformability of binary neutron star $\tilde \Lambda$ is related to $\Lambda_{1,2}$, the tidal deformabilities of two neutron stars, 
\begin{equation}
\tilde\Lambda = \frac{16}{13}\frac{(M_1+12 M_2) M_1^4\Lambda_1+(M_2+12 M_1) M_2^4\Lambda_2}{(M_1+M_2)^5}.
\end{equation}
The tidal deformability of binary neutron star $\tilde\Lambda$ is summarized in Fig.~\ref{fig:tid} for selected models.

\section{Distinguishability of Different Equations of State}
\label{sec:Fisher}

\begin{figure}[t]
\centering
\includegraphics[width=0.95\linewidth]{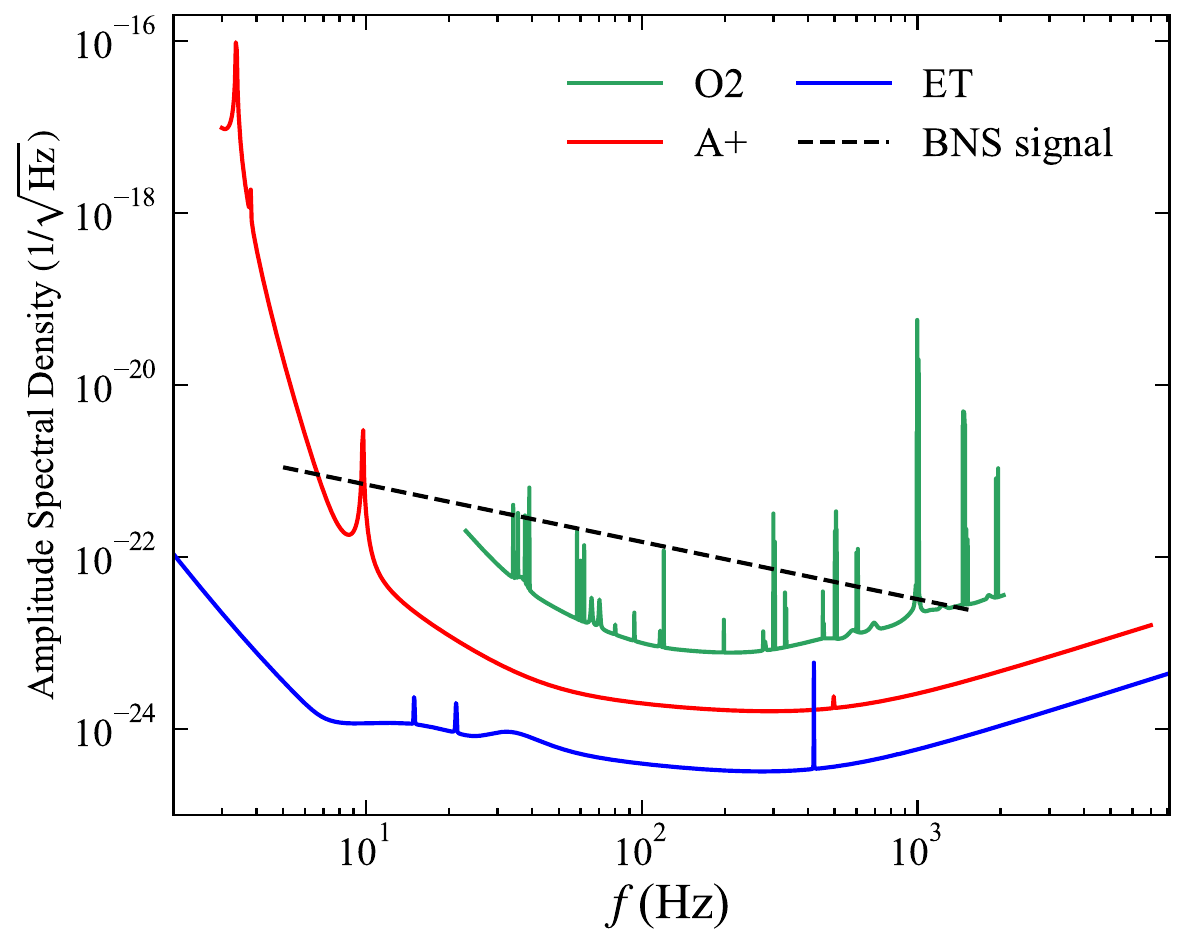}
\caption{Amplitude spectral densities of detector noise for Advanced LIGO during the O2 run, LIGO A$+$, and the Einstein Telescope. The O2 curve is the measured sensitivity~\cite{psd:GW170817}, whereas the LIGO A$+$ and Einstein Telescope curves are design sensitivities~\cite{Borhanian:2024}. The black dashed line means the amplitude of gravitational wave signal with the parameters given in Table~\ref{injection_parameters}.}
\label{fig:PSD}
\end{figure}

\begin{figure}[t]
\centering
\includegraphics[width=0.95\linewidth]{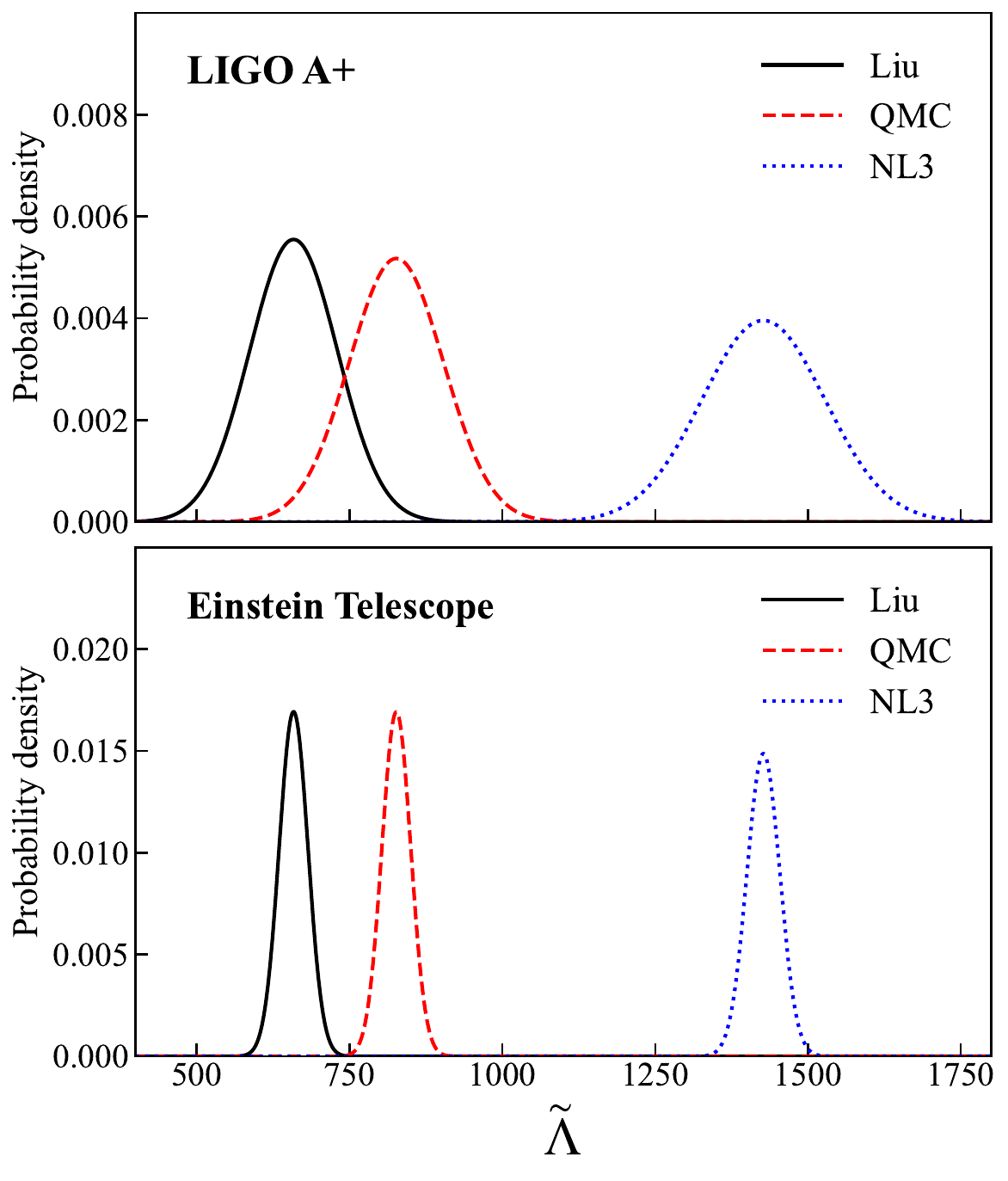}
\caption{Probability density function of the tidal deformability from GW170817 like signal for LIGO A$+$ (upper panel) and the Einstein Telescope (lower panel).}
\label{fig:Fisher}
\end{figure}

\begin{figure}[t]
\centering
\includegraphics[width=0.95\linewidth]{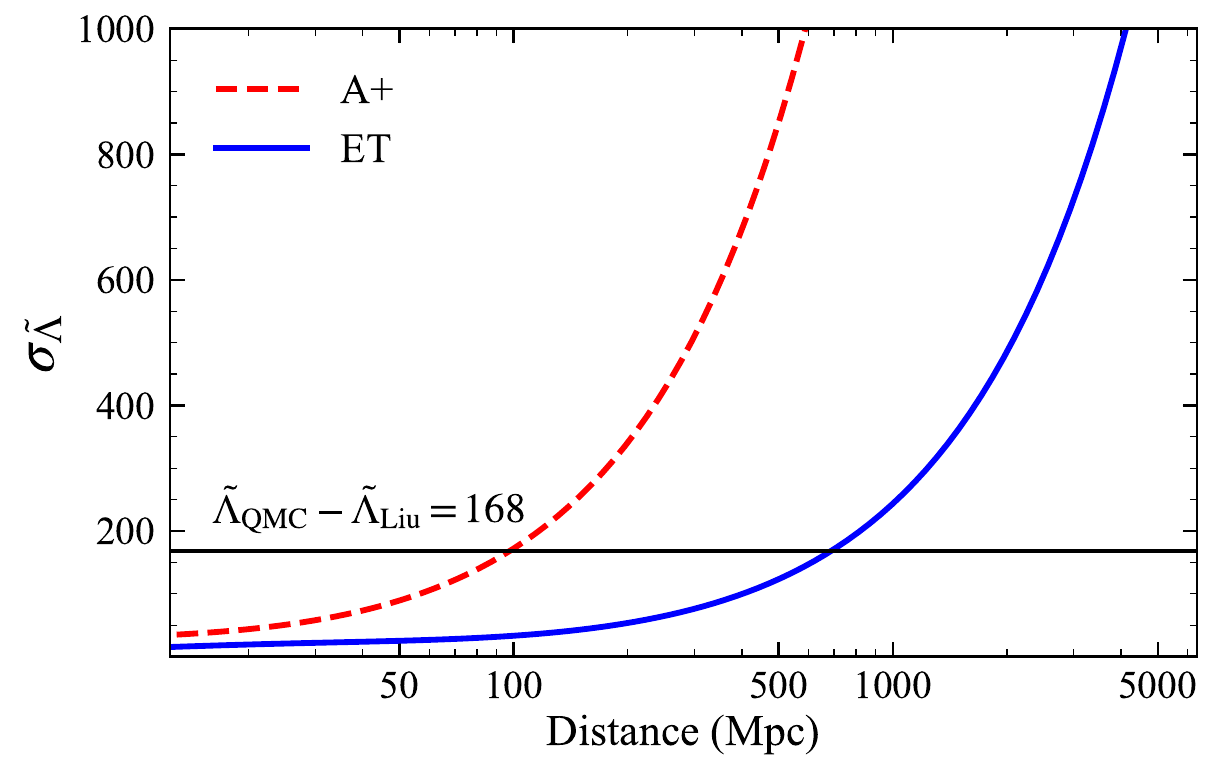}
\caption{Uncertainty in the binary tidal deformability, $\sigma_{\tilde{\Lambda}}$, as a function of source distance for LIGO A$+$ and the Einstein Telescope, evaluated for the Liu equation of state. The horizontal line indicates the difference in $\tilde{\Lambda}$ between the Liu and QMC models, $\tilde{\Lambda}_{\mathrm{QMC}}-\tilde{\Lambda}_{\mathrm{Liu}}=168$.}
\label{fig:distance}
\end{figure}

\begin{table}[b]
\centering
\caption{The injection parameters are chosen to be consistent with GW170817.
RA, DEC, $\iota$, and $D_L$ are the right ascension, declination, inclination
angle, and luminosity distance of the source, and $M_c$ and $\eta$ are the chirp
mass and symmetric mass ratio. We set $t_c = \phi_c = \psi = 0$ because $t_c$ and
$\phi_c$ do not affect our results, while $\psi$ is not constrained by GW170817.
$\Lambda_1$ and $\Lambda_2$ are the tidal deformabilities of the primary
($m_1 = 1.53\,M_\odot$) and secondary ($m_2 = 1.22\,M_\odot$) neutron stars, and
$\sigma_{\tilde\Lambda}$ is the $1\sigma$ uncertainty obtained from the Fisher
matrix.}
\label{injection_parameters}
\renewcommand{\arraystretch}{1.2}
\setlength{\tabcolsep}{2.0pt}

\begin{tabular*}{\columnwidth}{@{\extracolsep{\fill}}ccccccc@{}}
\hline
RA & DEC & $\iota$ & $D_L$ & $M_c$ & $\eta$ & $\chi$ \\
(rad) & (rad) & (rad) & (Mpc) & ($M_{\odot}$) & & \\
\hline
3.446 & $-0.4080$ & 2.548 & 39 & 1.186 & 0.2469 & 0.01 \\
\hline
\end{tabular*}

\vspace{0.35cm}

\begin{tabular*}{\columnwidth}{@{\extracolsep{\fill}}lccccc@{}}
\hline
Model & $\Lambda_1$ & $\Lambda_2$ & $\tilde{\Lambda}$
& $\sigma_{\tilde{\Lambda}}$ & $\sigma_{\tilde{\Lambda}}$ \\
 & & & & (A+) & (ET) \\
\hline
Liu & 306.2 & 1309 & 658.5 & 71.89 & 23.57 \\
QMC & 385.9 & 1640 & 826.6 & 77.08 & 23.58 \\
NL3 & 770.5 & 2622 & 1427 & 100.8 & 26.83 \\
\hline
\end{tabular*}

\end{table}

In this section, we briefly discuss verifying the equations of state in neutron stars using gravitational waves. 
Since the analytical estimation of the likelihood is impossible for the binary parameters using the observed gravitational waves, the numerical approaches, such as Markov Chain Monte Carlo and Nested sampling, have been used to estimate the binary parameters. However, these methods based on the Monte Carlo approach require huge computing power.
Fisher matrix analysis, which is a semi-analytic method, is an efficient method to overcome these defects.

Fisher matrix analysis is based on the following two approximations. Firstly, the noise of the detectors is assumed to be Gaussian. Secondly, the signal-to-noise ratio is assumed to be large enough. With these assumptions, the likelihood probability density has an N-dimensional Gaussian distribution near true values.
\begin{equation}
    p\left( \theta\ \vert\ x \right) \propto \mathrm{exp} \left[ - \frac{1}{2} \ \Gamma^{ij}\ \Delta\theta^i\ \Delta\theta^j  \right],
\end{equation}
\begin{equation} \label{original_Fisher}
    \Gamma^{ij} = \left\langle \frac{\partial h}{\partial \theta^i} \bigg\vert \frac{\partial h}{\partial \theta^j} \right\rangle
\end{equation}
where $\Gamma^{ij}, h,$ and $\theta^i$ represent the Fisher matrix, the waveform, and the physical parameter, respectively.
In this work, the parameters estimated from the Fisher matrix are $ \{ M_c, \eta, \chi_{\mathrm{eff}}, \tilde \Lambda, \delta \tilde \Lambda, t_c, \phi_c \}$, where $t_c$ is coalescence time, $\phi_c$ is coalescence phase, $M_c =(m_1 m_2)^{3/5}/(m_1+m_2)^{1/5}$ is chirp mass, $\eta = m_1 m_2 / (m_1+m_2)^2 $ is symmetric mass ratio and $\chi_{\mathrm{eff}} = (m_1 \chi_1 + m_2 \chi_2)/(m_1 + m_2)$ is effective spin, respectively.
Because correlations between the intrinsic and extrinsic parameters are weak, they are excluded from the Fisher-matrix analysis.
However, $t_c, \phi_c$ are included because they can be strongly correlated with the intrinsic parameters.

For a Gaussian prior, the prior information can be incorporated into the
Fisher matrix by adding the prior matrix
\begin{equation}
    \Gamma^P = \Gamma + \Gamma^0,
\end{equation}
where $\Gamma^P$ is the Fisher matrix including the prior, $\Gamma$ is the
original Fisher matrix [Eq.~(\ref{original_Fisher})] without the prior, and
$\Gamma^0$ is the prior information matrix.
The matrix $\Gamma^0$ is diagonal, and its $ii$ component is given by
$\Gamma^0_{ii} = 1/P_{\theta_i}$, where $P_{\theta_i}$ denotes the variance of
the Gaussian prior distribution on the parameter $\theta_i$, centred on the
injected value.
We set the prior $P_{\delta \tilde \Lambda} = 1000^2$ in our calculation for efficiency.

Because the Fisher matrix corresponds to the inverse of the covariance matrix ($\Sigma$), the standard deviations ($\sigma_i$) and correlations ($c_{ij}$) of the parameters can be easily calculated,
\begin{align}
    \Sigma = \Gamma^{-1},\\
    \sigma_i = \sqrt{ \Sigma_{ii} },\\
    c_{ij} = \frac{\Sigma_{ij}}{\sqrt{\Sigma_{ii} \Sigma_{jj} }}.
\end{align}
In general, the standard deviation is inversely proportional to the signal-to-noise ratio.

The Fisher matrix method has been commonly used in gravitational-wave data analysis, and its reliability has been extensively investigated.
In our previous work, we estimated the measurement error of binary tidal deformability using a GW170817-like signal with a signal-to-noise ratio of 32.4.
We found that the result of Fisher matrix was roughly consistent with the uncertainty obtained from the parameter-estimation of GW170817 (see Footnote 4 in Ref.~\cite{Park2025}).
Furthermore, since the detectors considered in this work have improved sensitivities, the same signal would yield a higher signal-to-noise ratio, and the Fisher matrix is therefore expected to provide more reliable parameter estimates.

To investigate the measurability of tidal deformability, we generate simulated signals and inject them into the second-generation (LIGO A$+$) and
third-generation (Einstein Telescope) detector configurations. 
Figure~\ref{fig:PSD} compares the sensitivity of Advanced LIGO measured during the O2 run with the design sensitivities of these two detectors.
The true values of the BNS parameters, listed in the upper panel of Table~\ref{injection_parameters}, are chosen to be consistent with GW170817.
The chirp mass is $1.186\,M_{\odot}$ and the mass ratio is $q = 0.80$ ($\eta = 0.2469$), corresponding to $m_1 = 1.53\,M_{\odot}$ and
$m_2 = 1.22\,M_{\odot}$, compatible with those of GW170817.
The spins are assumed to be aligned with the orbital angular momentum, with the neutron stars slowly rotating ($\chi = 0.01$).
The true values of the tidal deformability are obtained from three equations of state: Liu, QMC, and NL3.

We use the TaylorF2 waveform, which is based on the post-Newtonian (pN) approximation valid in the weak-field regime.
It therefore describes the inspiral phase of a binary neutron star merger effectively and is widely used owing to its simplicity.
In this work, mass and spin terms in TaylorF2 waveform are included up to 3.5 pN and tidal terms are included up to 7.5 pN.
We transform the additional tidal parameters appearing higher pN order into the quadrupolar tidal deformability by adopting universal relations~\cite{Park2025}.
The signal-to-noise ratios for A+ and Einstein Telescope are 110 and 617, respectively\footnote{The lower-frequency cutoff is set to 10 Hz for LIGO A$+$ and 5 Hz for the Einstein Telescope, while the upper-frequency cutoff is taken to be the innermost stable circular orbit (ISCO) frequency, $f_{\mathrm{ISCO}}=[6^{3/2}\pi(m_1+m_2)]^{-1}$. For the detector configuration adopted in this analysis, the A$+$ detector is placed at the LIGO Hanford site with an L-shaped geometry, whereas the Einstein Telescope is modeled as a triangular interferometer located at the Virgo site.}.

The posterior probability density functions (PDFs) of the binary tidal deformability are shown in Fig.~\ref{fig:Fisher}, and the corresponding $1\sigma$ uncertainties are listed in the lower panel of Table~\ref{injection_parameters}.
For LIGO A$+$, the posterior PDF for NL3 is clearly separated from other two posterior PDFs, whereas the posterior PDFs for Liu and QMC largely overlap. 
However, due to the enhanced sensitivity of the Einstein Telescope, the posterior PDF obtained with the Einstein Telescope is much narrower than that obtained with LIGO A$+$.
Therefore, the three posterior PDFs are clearly distinguishable in the Einstein Telescope.
From this figure, one can confirm that the measurement accuracy of the tidal deformability is much better with the Einstein Telescope than with LIGO A$+$.
Figure~\ref{fig:Fisher} also shows that the posterior width of $\tilde{\Lambda}$ tends to increase with the injected value of $\tilde{\Lambda}$.
This trend is consistent with previous injection-and-recovery studies of binary neutron star signals, including the analysis of GW170817~\cite{Abbott2019}.

Figure~\ref{fig:distance} shows the uncertainty in the binary tidal deformability, $\sigma_{\tilde{\Lambda}}$, as a function of source distance for LIGO A$+$ and the Einstein Telescope.
As the distance increases, the uncertainty increases due to the decrease in the signal-to-noise ratio.
The horizontal line represents the difference in the binary tidal deformability between the Liu and QMC models, $\tilde{\Lambda}_{\mathrm{QMC}}-\tilde{\Lambda}_{\mathrm{Liu}}=168$.
We regard the two models as distinguishable at the $1\sigma$ level out to the distance at which $\sigma_{\tilde{\Lambda}}$ becomes equal to this difference.
Since $\sigma_{\tilde{\Lambda}}$ itself depends on the underlying equation of state, we adopt for this criterion the value obtained for the Liu model, which has the smaller binary tidal deformability of the pair.
The uncertainty reaches this value at approximately 100 Mpc for LIGO A$+$, whereas the corresponding distance is approximately 700 Mpc for the Einstein Telescope.
This indicates that the Einstein Telescope can distinguish equations of state with relatively similar tidal deformabilities over a substantially larger distance than LIGO A$+$.

\section{Discussion}
\label{sec:diss}

The tidal deformability constrained by GW170817 provides an important probe of the neutron star equation of state. In this work, we used relativistic mean field theory with three parameterizations, Liu, NL3, and QMC, to construct neutron star equations of state and calculate the corresponding mass--radius relations and tidal deformabilities. Using Fisher matrix analysis, we then estimated the probability density functions of the binary tidal deformability for GW170817-like signals observed with LIGO A$+$ and the Einstein Telescope.

We found that the Einstein Telescope can constrain the tidal deformability much more accurately than LIGO A$+$, leading to a substantially improved distinguishability among the selected equations of state. In particular, for the Liu and QMC models, which predict relatively similar tidal deformabilities, the BNS source would need to be within approximately 100~Mpc for LIGO A$+$ to distinguish the two models at the $1\sigma$ level, whereas the Einstein Telescope extends this distance to approximately 700~Mpc.

In the present work the neutron star core has been described in terms of nucleonic degrees of freedom only. At the highest densities reached in the stellar center, however, additional degrees of freedom may appear, such as hyperons~\cite{Chatterjee:2016}, kaon condensation~\cite{Kaplan:1986,Lee:1996}, deconfined quark matter~\cite{Annala:2020,Han:2019}, or an admixture of dark matter~\cite{Ellis:2018}, which can modify the high-density equation of state and consequently affect the tidal deformability. Extending the present analysis to such equations of state is a natural continuation of this work.

\section*{ACKNOWLEDGEMENTS}
This work was supported by a 2-Year Research Grant of Pusan National University.

\end{document}